\documentclass[pre,twocolumn,nobalancelastpage,superscriptaddress,aps,notitlepage,10pt]{revtex4-1}
\usepackage{natbib}
\usepackage{times}
\usepackage{amssymb}
\usepackage{amsmath}
\usepackage{bm}
\usepackage{color}
\usepackage[colorlinks=true,urlcolor=blue,breaklinks,citecolor=blue]{hyperref}
\usepackage{graphicx}
\usepackage{braket}
\usepackage{subfigure}
\usepackage{xcolor}

\usepackage[utf8]{inputenc}

\normalfont
\usepackage{booktabs}
\usepackage{needspace}

\usepackage{multirow}

\usepackage{quantikz}
\usepackage{float}

\definecolor{fuchsia}{rgb}{1.0, 0.0, 1.0}

\renewcommand*{\thesection}{\arabic{section}}
\renewcommand*{\thesubsection}{\thesection.\arabic{subsection}}
\renewcommand{\figurename}{FIG}

\makeatletter
\def\fnum@figure{\figurename~\thefigure}
\def\@caption@fignum@sep{: }
\let\p@subsection\@empty
\makeatother

\begin{document}

\title{QOrder: Benchmarking classical and quantum learning of feature interactions by varying measurement body order} 

\author{Haitao Wang}
\affiliation{School of Artificial Intelligence, Anhui University, Hefei, Anhui, 230601, China}

\author{Cheng Xue}
\email{xcheng@iai.ustc.edu.cn}
\affiliation{Institute of Artificial Intelligence, Hefei Comprehensive National Science Center, Hefei, Anhui, 230088, China}

\author{Zhicheng Zhao}
\affiliation{School of Artificial Intelligence, Anhui University, Hefei, Anhui, 230601, China}

\author{Huanyu Liu}
\email{liuhuanyu@ustc.edu.cn}
\affiliation{Institute of Artificial Intelligence, Hefei Comprehensive National Science Center, Hefei, Anhui, 230088, China}

\author{Zhaoyun Chen}
\email{chenzhaoyun@iai.ustc.edu.cn}
\affiliation{Institute of Artificial Intelligence, Hefei Comprehensive National Science Center, Hefei, Anhui, 230088, China}

\author{Guoping Guo}
\affiliation{Laboratory of Quantum Information, School of Physics, University of Science and Technology of China, Hefei, Anhui, 230026, China}

\begin{abstract}
 \textbf{Abstract} In many machine learning tasks, the effect of one input feature depends on the values of others. In a quantum learning model, information about features can likewise be carried jointly by correlations among entangled qubits. This connection raises the question of how quantum and classical models learn interactions involving different numbers of features. We introduce QOrder, a synthetic dataset of nine binary classification tasks. At each input dimension, we generate tasks from a fixed quantum teacher circuit by varying the number of qubits in each measurement term. Fourier analysis shows that increasing this number produces targets whose Fourier components involve more features on average. Classical models trained on raw inputs generally lose accuracy as the mean interaction order increases. Providing periodic or explicit interaction features narrows the gap, yet all three quantum models achieve higher mean test accuracy than every classical model evaluated on each task. By making interaction order controllable, QOrder offers a way to identify which target structures favor quantum learning and to develop classical representations that better capture those structures.
 
 \textbf{Keywords} Quantum machine learning $\cdot$ feature interactions $\cdot$ synthetic classification datasets $\cdot$ measurement body order $\cdot$ Fourier analysis.
\end{abstract}

\maketitle

\section{Introduction}

In various machine learning tasks, the target depends both on individual input features and on their joint effects. Feature interactions arise when the effect of one feature on the target depends on the values of other features \cite{ref1}. Capturing these interactions can improve model performance. For example, AutoInt uses self-attention to learn high-order feature interactions for click-through rate prediction \cite{ref2}. Classical and quantum models alike take inputs, adjust their parameters during training, and produce outputs. A quantum model can encode the features of an input vector on separate qubits, couple those qubits through entangling gates, and use joint measurements to produce an output \cite{ref3,ref4}. Entanglement is a resource specific to quantum systems and may be more potential in learning feature interactions.

Studies of quantum advantage in machine learning have explored both computational speed-ups and the benefits of quantum information resources. On the computational side, Liu et al. proved a speed-up for a family of classification problems under the assumption that discrete logarithms are hard to compute classically \cite{ref5}. In our earlier work, we proposed an end-to-end quantum vision transformer and analyzed the computational cost of its forward and backward passes \cite{ref6}. Whether these theoretical gains translate into shorter runtimes on practical machine learning tasks remains open. From an information-theoretic perspective, Huang et al. showed that storing and jointly measuring quantum states can reduce the number of experiments needed to predict certain physical properties \cite{ref7}. Zhao and Deng showed that shared entanglement can reduce communication in a nonlocal learning task \cite{ref8}. Bowles et al. found that removing entanglement often preserved or improved accuracy on the classical datasets they studied \cite{ref9}. K{\"u}bler et al. offered a complementary theoretical perspective, linking quantum-kernel learning performance to the alignment between the target function and the functions favored by the kernel \cite{ref10}. Their results raise the broader question of which properties of a learning task favor quantum models.

In this work, we investigate how the performance of classical and quantum models varies with the structure of feature interactions in the target function. To this end, we introduce QOrder, a synthetic dataset comprising nine binary classification tasks with different interaction structures. At each input dimension, we fix the quantum teacher circuit and generate tasks by varying the measurement body order $O$, defined as the number of qubits on which each measurement term acts nontrivially. Each readout defines a continuous score function that we threshold to obtain a binary classification task.

Fourier analysis showed that the mean Fourier interaction order increased monotonically with measurement body order $O$ across the classification tasks at each input dimension. This mean counts the number of input features in a Fourier term, weighted by the term's share of the total Fourier energy. The effective number of contributing Fourier coefficients also increased, while the frequencies available to each input feature remained fixed. Varying $O$ therefore lets us tune how many input features contribute jointly to the target score on average.

We examined how the performance of classical and quantum models varied across tasks with different feature interaction structures. Classical models trained on raw inputs performed worst overall. On every task, adding periodic features or explicit feature products improved on the best raw-input result. All three quantum models achieved higher mean test accuracy than every classical model tested on each of the nine tasks. As the mean interaction order increased, accuracy generally declined for classical models trained on raw inputs. Classical models with structured features and quantum models did not consistently follow this trend. By varying the target interactions in a controlled setting, QOrder makes it possible to study which interaction structures favor quantum models and how far classical models can close the gap by representing those interactions explicitly.

\section{Related Work}
\label{Section3}

\subsection{Quantum machine learning datasets}

Comparisons of classical and quantum models span different datasets and evaluation settings. Bowles, Ahmed and Schuld evaluated 12 quantum models on 160 datasets from six binary task families and compared them with classical models \cite{ref9}. Other studies extended these comparisons to standard datasets and industrial images \cite{ref11}. Quantum kernel studies also examined the effects of kernel construction and training choices \cite{ref12}. Lee and Choi organized evaluation around representation, processing and optimization \cite{ref13}. These comparisons differ in scope, and their results require interpretation in the context of the selected tasks, model representations and evaluation protocols.

Shared datasets and controlled synthetic tasks provide data resources for these comparisons. QDataSet provides data generated by simulations of quantum systems \cite{ref14}. MNISQ encodes classical image data as quantum circuits, providing both the circuits and their classical descriptions \cite{ref15}. Synthetic tasks with specified target properties support comparisons of learning performance across different target functions. QuApprox varies the order of nonlinearity to assess the approximation capabilities of variational quantum circuits \cite{ref16}. The parity task used in higher-order quantum attention specifies interactions through a hidden input subset \cite{ref17}. The subset size determines how many input coordinates jointly enter the target. Teacher--student studies use a quantum teacher to generate target outputs and compare the representational capacities of different quantum neural networks \cite{ref18}.

QOrder builds on the teacher--student approach to examine how target feature interactions relate to learning performance. In the parity task, the interacting variables are specified directly through an input subset. QOrder instead generates targets by varying the measurement body order of a quantum teacher. Because the teacher circuit couples qubits before measurement, a target generated at a given measurement body order can contain terms of several Fourier interaction orders. Fourier analysis characterizes these interactions in the continuous teacher score functions underlying the classification tasks. This characterization provides a basis for relating differences in classical and quantum learning performance to the interaction structure of the targets.

\subsection{Quantum representations and Fourier structure}

Quantum feature maps encode inputs as quantum states, with state overlaps defining kernels \cite{ref3,ref19}. This kernel formulation links the encoding to the functions a model can represent \cite{ref20}. Learning performance depends partly on the geometry that classical and quantum kernels induce on the data \cite{ref21} and the target's alignment with a kernel's leading eigenfunctions \cite{ref10}. Studies of specific tasks have examined the effects of representation on sample requirements \cite{ref22}. Generalization bounds relate the gap between training and expected error to sample size and the number of trainable gates \cite{ref23}. Effective dimension characterizes model capacity through the geometry of the parameter space \cite{ref24}. Experiments with randomized labels distinguish fitting capacity from generalization on structured data \cite{ref25}. Studies of circuit expressibility and entangling capability characterize the quantum states a circuit can prepare \cite{ref26}. Barren-plateau analyses examine gradient concentration near zero for specific circuit ensembles and cost functions \cite{ref27,ref28}. These studies describe learning models through their representations, capacity, generalization and trainability. Alongside these model properties, the interaction structure of the target function provides a complementary basis for comparing learning performance.

Fourier analysis makes the input dependence of quantum models explicit. Encoding gates determine which frequencies can appear in the output of a parameterized quantum circuit \cite{ref29}. Repeated input encoding can introduce higher harmonics and expand the range of functions a circuit can approximate \cite{ref30,ref31}. Single-qubit approximation studies examine both the available frequencies and the extent to which their Fourier coefficients can vary \cite{ref32,ref33}. Casas and Cervera-Lierta showed that some circuit architectures lack sufficient degrees of freedom to vary all coefficients of a multidimensional Fourier series independently \cite{ref34}. The accessible frequency set also enters generalization bounds that depend on the encoding \cite{ref35}. A recent perspective reviewed how this Fourier framework connects data encoding, expressivity and learning in quantum neural networks \cite{ref36}.

For functions with multiple inputs, Fourier interaction order describes how many input coordinates participate in a Fourier term. Functions with the same interaction order can have different distributions of Fourier energy across their coefficients. For example, $\sin x_1\sin x_2$ and $\sin x_1\sin x_2+\sin x_3\sin x_4$ both contain only second-order Fourier terms, with energy equally distributed over four and eight coefficients, respectively. In QOrder, we characterize these complementary aspects of the continuous teacher functions using mean Fourier interaction order and effective spectral size. At each input dimension, the available frequencies remain fixed, allowing us to compare learning performance across targets with different interaction structures.

\begin{figure*}[t]
    \centering
    \includegraphics[width=\textwidth]{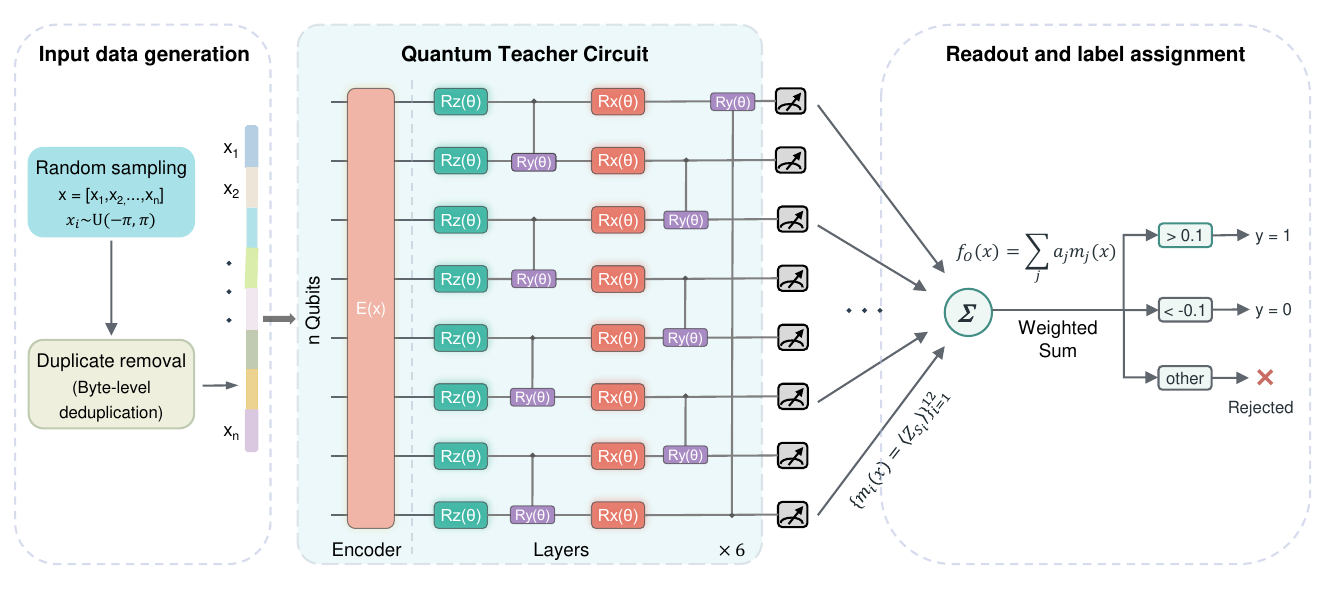}
    \caption{QOrder data generation, illustrated for $n=8$. After uniform sampling and duplicate removal, each input is encoded by $E(\mathbf{x})$ and passed through the teacher circuit $U_{\mathrm{T}}$, which is fixed for each input dimension. The expectation value of the order-$O$ observable $M_O$ is then thresholded to select samples and assign binary labels.}
    \label{fig:qorder-generation}
\end{figure*}

\subsection{Classical representations and feature interactions}

Fourier-based classical surrogates can reproduce the input--output functions of trained quantum models, and the same Fourier representations can also be fitted directly to data \cite{ref37}. Tensor-network formulations reveal structure in the coefficient tensors of quantum models \cite{ref38} and connect them to tensor-train representations used in supervised learning \cite{ref39,ref40}. In tensor-network regression with polynomial features, interaction decompositions group terms by the number of input coordinates in each product. This grouping is used to assess the contribution of each interaction order \cite{ref41}. These connections between representations do not imply identical fitted coefficients across models. In comparisons with classical random-feature models, both model types shared the same Fourier feature map. The coefficient vectors of variational quantum models had different norms from those of the classical minimum-norm least-squares solutions \cite{ref42}.

Studies of classical neural networks examine learning through both frequency structure and feature interactions. Spectral-bias analyses found a preference for low-frequency components in the networks studied \cite{ref43}. In low-dimensional settings, Fourier feature mappings improved the learning of high-frequency functions \cite{ref44}, while periodic activations supported representations of signals and their derivatives \cite{ref45}. Feature interaction studies examine which input coordinates occur together and how this structure relates to learnability. For sparse functions of binary inputs, Abbe et al. studied two-layer networks trained by stochastic gradient descent in the mean-field regime. They linked learnability in this setting to the merged-staircase property \cite{ref46}. This property requires an ordering of the function's nonzero terms in which each term introduces at most one previously unseen input coordinate. In QOrder, Fourier terms involving multiple input coordinates contain only the first harmonic along each participating coordinate. This distinguishes Fourier interaction order from the frequency along an individual coordinate.

Tabular-learning studies compare models under common protocols and examine relationships between dataset properties and model bias \cite{ref47,ref48}. In QOrder, different classical representations supply models with different aspects of the target structure. Raw-input models must learn periodic dependence and cross-coordinate interactions from the input coordinates. Coordinate-wise periodic features provide sine and cosine components, leaving their combinations to be learned. Explicit interaction features additionally provide products involving multiple input coordinates. Following the grouping approach used in interaction decompositions \cite{ref41}, we compare features of a given interaction order with feature sets that also include lower-order products. These comparisons examine how classification performance varies with the classical input representation across tasks with different feature interaction structures. They also provide classical baselines for evaluating quantum students on the same tasks.

\section{Methods}
\label{Section4}

This section describes how QOrder constructs a family of classification tasks by varying the measurement body order. For each task, we use the Fourier representation of the teacher function to characterize how input features jointly shape its output. We describe the quantum and classical models evaluated on these tasks and the common protocol used to compare their classification performance.

\subsection{Construction of the QOrder task family}
\label{subsec:qorder_construction}

QOrder comprises nine classification tasks, one for each combination of input dimension $n\in\{8,12,16\}$ and measurement body order $O\in\{2,4,6\}$. Structural analyses also include measurement body orders $O=3$ and $O=5$. All comparisons across measurement body orders are made at fixed input dimension. For each task, we record the teacher circuit and parameters, measurement supports and weights, retained samples, and data splits. Figure~\ref{fig:qorder-generation} summarizes the workflow used to generate these classification datasets.

We sample candidate input vectors $\mathbf{x}=(x_1,\ldots,x_n)^\top$ uniformly from $[-\pi,\pi]^n$ and remove duplicate vectors. The $n$-qubit register is initialized in the all-zero state $\lvert0^n\rangle\equiv\lvert0\rangle^{\otimes n}$. Each coordinate $x_i$ is encoded once on its corresponding qubit through an $R_y(x_i)$ rotation. The tensor product of these single-qubit rotations defines the input encoding operator
\begin{equation}
E(\mathbf{x})=\bigotimes_{i=1}^{n}R_y(x_i).
\tag{1}
\label{eq:qorder_encoding}
\end{equation}

For each input vector $\mathbf{x}$, the teacher assigns the continuous score
\begin{equation}
f_O(\mathbf{x})=\langle0^n|E^\dagger(\mathbf{x})U_{\mathrm{T}}^\dagger M_OU_{\mathrm{T}}E(\mathbf{x})|0^n\rangle,
\tag{2}
\label{eq:qorder_teacher_score}
\end{equation}
where $U_{\mathrm{T}}$ is the fixed teacher circuit and $M_O$ is a measurement observable comprising a weighted sum of 12 Pauli-$Z$ measurement terms:
\begin{equation}
M_O = \sum_{j=1}^{12} a_j Z_{S_j}, \qquad Z_{S_j} = \prod_{i \in S_j} Z_i.
\tag{3}
\label{eq:qorder_measurement}
\end{equation}
Here, $a_j$ is the weight of term $j$, and $S_j$ is its measurement support. This support contains the indices of the qubits on which the term acts nontrivially. The $n$-qubit operator $Z_i$ acts as Pauli $Z$ on qubit $i$ and as the identity $I$ on all other qubits. Each support contains exactly $O$ qubit indices, so $|S_j|=O$. The weights are normalized to satisfy the condition $\sum_{j=1}^{12}a_j^2=1$.

The teacher circuit $U_{\mathrm{T}}$ comprises six layers with periodic nearest-neighbor connections arranged in a brick-wall pattern, as shown in Fig.~\ref{fig:qorder-generation}. Its parameters are taken from the first six layers of a fixed ten-layer parameter bank. Within each input dimension, all classification tasks share the same input encoding, teacher architecture and teacher parameters.

For each $(n,O)$, we uniformly sample 12 distinct subsets from the $\binom{n}{O}$ possible $O$-element subsets as measurement supports. The magnitudes of the raw weights are sampled from $[0.2,1]$, and the resulting weight vector is normalized to unit Euclidean norm. All instances follow these sampling rules, and each measurement configuration remains fixed throughout data generation for its corresponding instance.

We discard candidate samples whose continuous scores $f_O(\mathbf{x})$ lie in the closed interval $[-0.1,0.1]$ and assign binary labels to the remaining samples as follows:
\begin{equation}
y(\mathbf{x})=\begin{cases}
1, & f_O(\mathbf{x})>0.1,\\
0, & f_O(\mathbf{x})<-0.1.
\end{cases}
\tag{4}
\label{eq:qorder_labels}
\end{equation}

Sampling continues until 1,500 samples have been retained for each class. Each dataset contains 3,000 samples, which are split into 1,800 training, 600 validation and 600 test samples using stratification by class. The final data distribution results from margin filtering and class balancing of the uniformly sampled candidate inputs. Details of teacher parameter generation and storage, data recording and consistency checks are provided in Appendix~\ref{app:qorder_implementation}.

\begin{figure*}[t]
    \centering
    \includegraphics[width=\textwidth]{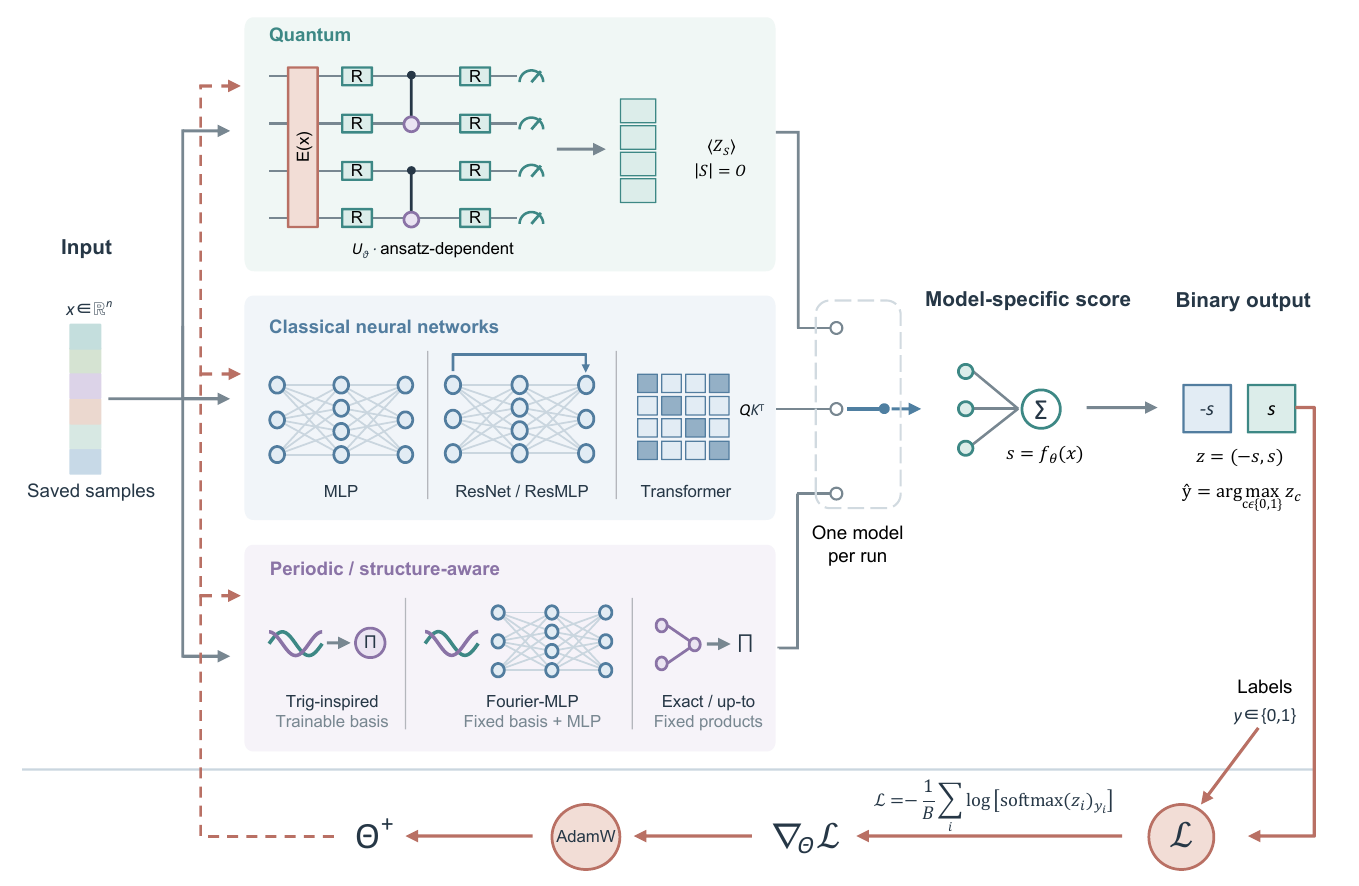}
    \caption{Learning models and training workflow.
        Quantum students, raw-input networks and structured classical
        models map the same examples within each task to class scores.
        The diagram shows their representations and the shared
        progression from predictions to training loss.}
    \label{fig:qorder_learning_workflow}
\end{figure*}

\subsection{Fourier analysis of the teacher functions}

To characterize the feature interactions underlying each classification task, we express the continuous teacher function $f_O(\mathbf{x})$ defined in Eq.~\eqref{eq:qorder_teacher_score} as a Fourier series. Each input coordinate is encoded once through an $R_y$ rotation, restricting the available frequencies in that coordinate to $\{-1,0,1\}$ \cite{ref29}. The teacher function can therefore be written in the form
\begin{equation}
f_O(\mathbf{x}) = \sum_{\omega \in \{-1,0,1\}^{n}} c_\omega e^{\mathrm{i}\omega \cdot \mathbf{x}}.
\tag{5}
\label{eq:qorder_fourier_expansion}
\end{equation}
Here, $c_\omega$ is the Fourier coefficient associated with the frequency vector $\omega$, whose component $\omega_i$ specifies the frequency of input coordinate $x_i$. The nonzero components of $\omega$ identify the input coordinates involved in the corresponding Fourier term. We therefore define the Fourier interaction order as the number of nonzero components:
\begin{equation}
k(\omega) = \|\omega\|_0.
\tag{6}
\label{eq:qorder_interaction_order}
\end{equation}
This interaction order need not coincide with the measurement body order $O$. The teacher circuit couples qubits before measurement, so a fixed $O$ can give rise to Fourier components with different interaction orders.

The Fourier coefficients are computed directly from the teacher circuit and measurement observable, as detailed in Appendix~\ref{app:pauli_fourier}. Appendix~\ref{app:energy_consistency} describes the energy consistency check based on Parseval's identity.

We evaluate Fourier energy under the uniform input distribution on $[-\pi,\pi]^n$, without applying the margin filtering or class balancing used to construct the classification datasets. The normalized energy of each Fourier component is defined as
\begin{equation}
q_\omega = \frac{|c_\omega|^2}{\sum_\nu |c_\nu|^2}.
\tag{7}
\label{eq:qorder_normalized_energy}
\end{equation}

The fraction of total Fourier energy carried by terms of interaction order $k$ is
\begin{equation}
E_k = \sum_{\omega:\|\omega\|_0=k} q_\omega, \qquad k=0,\ldots,n.
\tag{8}
\label{eq:qorder_order_energy}
\end{equation}
These fractions satisfy $\sum_{k=0}^{n} E_k=1$. We summarize the Fourier coefficient distribution using two complementary descriptors:
\begin{equation}
\bar{k}_F = \sum_{k=0}^{n} kE_k, \qquad N_{\mathrm{eff},F} = \frac{1}{\sum_\omega q_\omega^2}.
\tag{9}
\label{eq:qorder_fourier_descriptors}
\end{equation}

The mean Fourier interaction order $\bar{k}_F$ is the energy-weighted number of participating input variables. The effective spectral size $N_{\mathrm{eff},F}$ measures the effective number of coefficients contributing to the total Fourier energy. It equals the number of nonzero coefficients when their energies are equal. Both descriptors include the zero-frequency term in the coefficient distribution.

For comparisons in the figures, we also report the scaled descriptors
\begin{equation}
\widetilde{k}_F = \frac{\bar{k}_F}{n}, \qquad \widetilde{N}_{\mathrm{eff},F} = \frac{\log_2 N_{\mathrm{eff},F}}{n \log_2 3}.
\tag{10}
\label{eq:qorder_scaled_descriptors}
\end{equation}

These transformations provide a common display scale and preserve the ordering of configurations at fixed $n$. We assess structural trends across measurement body orders within each input dimension.

\subsection{Learning models and evaluation protocol}
We compare three quantum student architectures with classical models using different input representations (Fig.~\ref{fig:qorder_learning_workflow}). All models are trained on the classification datasets constructed in Section~\ref{subsec:qorder_construction}. The classical models include raw-input networks, networks with fixed periodic features, and models with explicit interaction features.

\emph{Local-XXYY} uses $R_y$ input encoding and $R_{xx}$ and $R_{yy}$ interaction gates. \emph{Phase-interaction} uses $R_y$ input encoding and $R_{zz}$ interaction gates. \emph{Hadamard-phase} applies Hadamard gates followed by $R_z$ input encoding and uses $R_{zz}$ interaction gates. Each quantum student reads out the expectation values of all order-$O$ Pauli-$Z$ products. These expectation values form $F=\binom{n}{O}$ features, which are passed directly to the classification head.

The teacher-circuit model uses the teacher architecture at a fixed depth of six layers, with randomly initialized trainable parameters. Its hypothesis class contains the teacher decision boundary. It serves as a representability control alongside the three alternative quantum student architectures.

The raw-input classical models are an MLP, a ResMLP with residual connections \cite{ref49}, and a Transformer based on self-attention \cite{ref50}. Each model is evaluated at small, medium and large capacities. Fourier-MLP uses the fixed feature vector $[\sin x,\cos x]$ as input to an MLP and is evaluated at the same three capacities. These configurations compare models operating on the original coordinates with models supplied with a fixed periodic representation. All four model families use trainable output projections to produce $F$ features before classification.

The trig-inspired model forms products of trainable coordinate-wise trigonometric functions over all $O$-element coordinate subsets, followed by LayerNorm. The explicit Fourier models instead use fixed sine and cosine features. For every $O$-element coordinate subset, Fourier-exact-$O$ includes all products formed by choosing either $\sin x_i$ or $\cos x_i$ for each coordinate. Fourier-upto-$O$ includes the corresponding products at orders $1,\ldots,O$ and the constant feature $1$. Both feature sets are constructed independently of the teacher's 12 measurement supports.

Within each task, all models use the same form of classification head, with input dimensions determined by their feature representations and parameters trained independently for each model. Each head produces two logits for binary classification. Training updates the head and any trainable backbone parameters. For the explicit Fourier models, the feature maps remain fixed throughout training, so all trainable parameters belong to their linear classification heads.

All models and training runs within a task use the same training, validation and test split. Training uses cross-entropy loss, AdamW \cite{ref51} and a cosine-annealed learning rate \cite{ref52}. For each run, the checkpoint with the highest validation accuracy is retained. The teacher and measurement configuration remain fixed across training seeds, so repeated runs evaluate training variability on the same recorded task.

\begin{figure}[b]
    \centering
    \includegraphics[width=\linewidth]{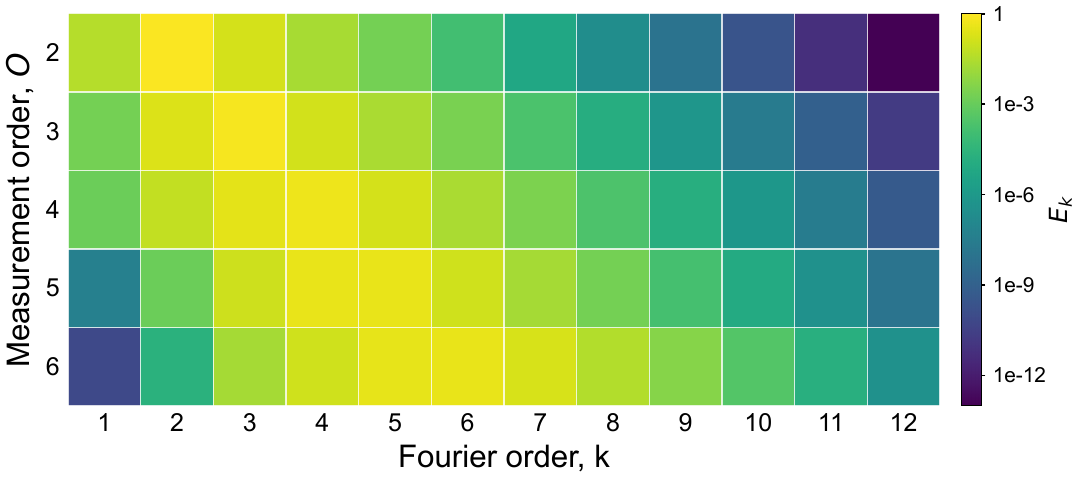}
    \caption{Fourier energy across input interaction orders in 12 dimensions. The heatmap shows the energy fraction $E_k$ at input interaction orders $k=1,\ldots,12$ for measurement body orders $O=2,\ldots,6$. The color scale is logarithmic. The zero-order contribution is omitted because $E_0=0$ for all five configurations.}
    \label{fig:fourier_energy}
\end{figure}

Quantum circuit depth is selected separately for each student architecture and task from one to six layers. For each depth, validation accuracies at the retained checkpoints are averaged across five training seeds. The depth with the highest mean is selected; ties in the unrounded means favor the shallower circuit. Test results are reported for the retained checkpoints at the selected depth. Classical capacity settings are reported separately to retain the observed dependence of performance on model capacity. Test accuracies are evaluated on the held-out test set and summarized as means and sample standard deviations across the five seeds. Details of the quantum student circuits, classical model architectures and capacity settings, and training settings are provided in Appendix~\ref{app:model_training}.

\begin{table*}[tbp]
\centering
\caption{Test accuracy on QOrder (\%). Values are means (sample standard deviations) across five training seeds for each fixed task and data split. Quantum circuit depths were selected separately for each student and task by maximizing mean validation accuracy across the five seeds. S, M and L denote small, medium and large classical configurations. The three panels correspond to $n=8$, $n=12$ and $n=16$.}
\label{tab:test_accuracy}
\footnotesize
\setlength{\tabcolsep}{2.5pt}
\renewcommand{\arraystretch}{1.12}

\begin{tabular*}{\textwidth}{
@{\extracolsep{\fill}}l
ccc@{\hspace{0.9em}}
ccc@{\hspace{0.9em}}
ccc@{}
}
\toprule
\multicolumn{1}{c}{\multirow{2}{*}{\small Model}}
& \multicolumn{3}{c}{$n=8$}
& \multicolumn{3}{c}{$n=12$}
& \multicolumn{3}{c}{$n=16$} \\
\cmidrule(lr){2-4}
\cmidrule(lr){5-7}
\cmidrule(l){8-10}
& $2O$ & $4O$ & $6O$
& $2O$ & $4O$ & $6O$
& $2O$ & $4O$ & $6O$ \\
\midrule
\addlinespace[2pt]
Hadamard-phase
& 98.60(0.38) & 97.77(0.65) & 97.73(2.94)
& 98.57(0.45) & 96.13(1.24) & 97.67(2.81)
& 96.90(0.60) & 86.90(1.66) & 86.43(6.53) \\
\addlinespace[2pt]
Local-XXYY
& 95.63(0.62) & 98.30(0.32) & 98.77(0.22)
& 97.53(0.40) & 95.80(0.55) & 98.90(0.32)
& 93.73(0.80) & 83.03(0.88) & 85.07(2.17) \\
\addlinespace[2pt]
Phase-interaction
& 98.37(0.25) & 98.37(0.25) & 99.57(0.22)
& 98.40(0.15) & 96.80(0.27) & 99.00(0.12)
& 96.13(0.83) & 89.33(1.28) & 92.40(1.04) \\
\addlinespace[1pt]
\noalign{\vskip2pt\nointerlineskip\hbox to\textwidth{\leaders\hbox{\rule{2pt}{0.4pt}\kern2pt}\hfill}\vskip2pt\nointerlineskip}
\addlinespace[1pt]
MLP-S
& 69.00(1.84) & 61.57(2.52) & 54.53(1.56)
& 61.13(2.78) & 53.27(2.97) & 52.13(1.35)
& 71.70(2.71) & 56.23(3.88) & 50.07(2.24) \\
\addlinespace[2pt]
MLP-M
& 72.73(1.55) & 64.00(2.40) & 57.23(1.42)
& 65.47(0.72) & 54.67(2.32) & 52.77(1.22)
& 72.30(0.95) & 52.83(2.42) & 49.10(2.80) \\
\addlinespace[2pt]
MLP-L
& 74.43(2.00) & 68.83(1.24) & 61.33(1.53)
& 67.53(2.92) & 53.07(3.75) & 53.83(0.63)
& 73.07(1.24) & 55.43(2.83) & 50.60(0.72) \\
\addlinespace[2pt]
ResMLP-S
& 82.03(2.44) & 68.47(3.84) & 55.33(4.46)
& 72.80(2.51) & 62.60(2.91) & 54.47(1.86)
& 74.77(0.82) & 65.70(2.43) & 51.63(2.10) \\
\addlinespace[2pt]
ResMLP-M
& 82.77(2.01) & 71.03(2.24) & 61.63(1.81)
& 76.17(3.33) & 65.33(1.15) & 53.43(3.20)
& 74.50(2.46) & 66.97(2.71) & 50.83(1.79) \\
\addlinespace[2pt]
ResMLP-L
& 85.27(2.69) & 73.83(1.30) & 65.47(1.40)
& 77.40(2.61) & 67.87(2.28) & 54.13(1.15)
& 75.87(0.92) & 66.70(2.84) & 50.00(0.33) \\
\addlinespace[2pt]
Transformer-S
& 86.10(1.48) & 54.47(1.92) & 53.63(1.23)
& 75.83(5.76) & 51.13(1.58) & 49.73(1.32)
& 77.80(0.80) & 48.80(1.28) & 50.37(0.79) \\
\addlinespace[2pt]
Transformer-M
& 87.50(1.74) & 52.83(1.58) & 52.63(1.40)
& 80.27(6.01) & 51.33(1.36) & 49.93(1.16)
& 76.90(0.85) & 48.70(1.02) & 51.23(1.02) \\
\addlinespace[2pt]
Transformer-L
& 85.73(1.59) & 53.20(0.81) & 53.80(1.23)
& 74.57(9.51) & 49.70(0.92) & 51.30(0.95)
& 77.30(0.36) & 49.37(0.82) & 51.10(1.15) \\ 
\addlinespace[1pt]
\noalign{\vskip2pt\nointerlineskip\hbox to\textwidth{\leaders\hbox{\rule{2pt}{0.4pt}\kern2pt}\hfill}\vskip2pt\nointerlineskip}
\addlinespace[1pt]
Fourier-MLP-S
& 91.13(1.01) & 76.00(2.49) & 73.60(1.89)
& 90.97(0.70) & 68.67(0.71) & 52.57(2.86)
& 85.00(1.30) & 69.93(3.52) & 51.10(1.73) \\
\addlinespace[2pt]
Fourier-MLP-M
& 93.27(0.84) & 83.07(2.16) & 78.27(1.04)
& 92.23(0.85) & 72.43(1.89) & 52.47(2.66)
& 86.23(0.77) & 69.17(2.05) & 50.10(2.19) \\
\addlinespace[2pt]
Fourier-MLP-L
& 93.73(0.58) & 87.23(1.12) & 81.40(1.81)
& 92.43(0.53) & 73.33(1.46) & 54.10(1.44)
& 86.33(0.42) & 69.13(2.06) & 51.07(1.69) \\
\addlinespace[2pt]
Trig-inspired
& 88.87(0.22) & 70.33(6.25) & 70.13(3.63)
& 93.43(0.19) & 77.70(1.76) & 66.47(12.18)
& 87.17(0.83) & 54.60(1.51) & 51.67(1.93) \\
\addlinespace[2pt]
Fourier-exact-$O$
& 87.67(0.17) & 71.77(0.80) & 77.23(0.25)
& 90.80(0.27) & 64.90(1.38) & 69.47(2.18)
& 70.83(0.69) & 55.57(1.22) & 56.37(0.83) \\
\addlinespace[2pt]
Fourier-upto-$O$
& 91.97(0.22) & 91.87(0.25) & 97.27(0.32)
& 93.03(0.25) & 77.33(1.03) & 69.13(0.90)
& 84.83(0.53) & 61.43(1.38) & 56.40(1.35) \\
\bottomrule
\end{tabular*}

\end{table*}

\section{Results}
\label{Section5}
Following the protocol in Section~\ref{Section4}, we examined the Fourier structure of the teacher functions and classification performance across measurement body orders at each fixed input dimension. Validation results determined the quantum-student depths, and trainable parameter counts described the configurations used in the model comparisons.

\begin{figure}[tbp]
    \centering
    \includegraphics[width=\linewidth]{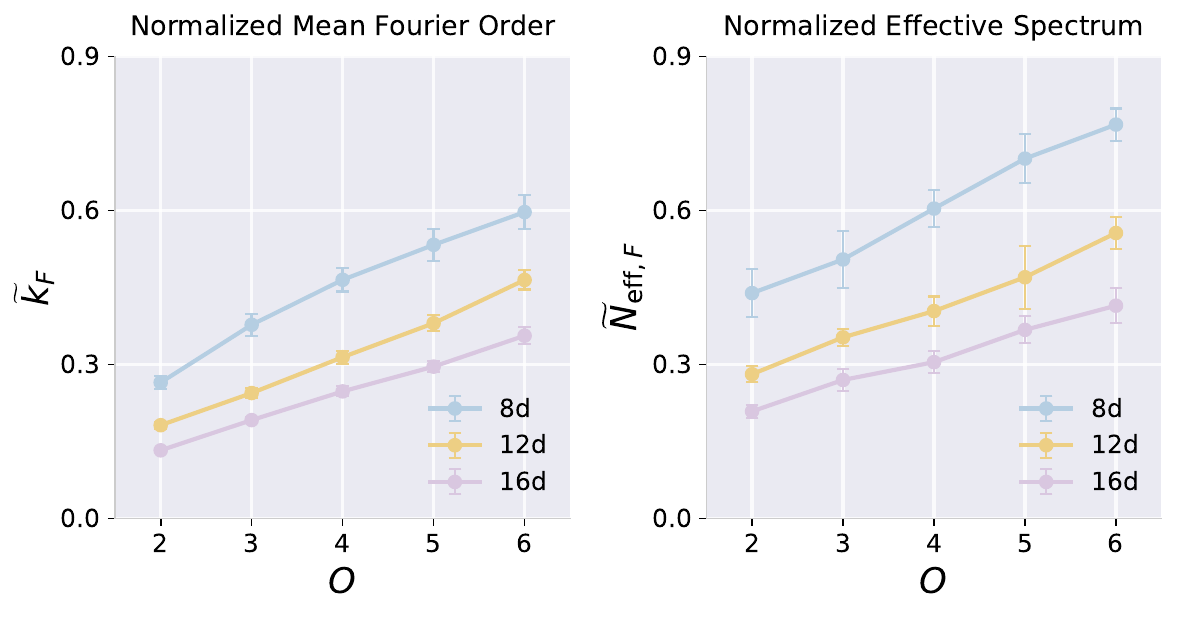}
    \caption{Fourier descriptors of the teacher functions. The panels show the normalized mean Fourier interaction order $\widetilde{k}_F$ and the normalized logarithmic effective spectral size $\widetilde{N}_{\mathrm{eff},F}$. Each curve shows the mean across ten teacher parameter configurations at a fixed input dimension (error bars, $\pm 1$ sample standard deviation). The structural analysis includes $O=2,3,4,5,6$, whereas the classification tasks use $O=2,4,6$.}
    \label{fig:fourier_descriptors}
\end{figure}

\subsection{Fourier structure varies with measurement body order}
\label{subsec:fourier_structure}

We randomly selected one of ten teacher parameter configurations to generate the classification datasets used for model training and evaluation. Fig~\ref{fig:fourier_energy} shows the Fourier energy distribution for the selected configuration in 12 dimensions. As measurement body order $O$ increased, Fourier energy shifted towards terms involving more input features. For $O=2,3,4$, the dominant interaction order $k$ matched the measurement body order $O$. Terms with $k=2$, for example, accounted for about 80\% of the total energy at $O=2$. At $O=5$, the energy shares for $k=4$ and $k=5$ were each close to 40\%. A similar pattern held at $O=6$, where the shares for $k=5$ and $k=6$ were each about one-third. At these higher measurement body orders, several interaction orders contributed substantial fractions of the total energy.

For the selected teacher configuration, the mean Fourier interaction order increased monotonically across $O=2,4,6$ at each input dimension. The same trend held for each of the ten teacher parameter configurations. Fig.~\ref{fig:fourier_descriptors} summarizes these trends using the normalized descriptors defined in Eq.~\eqref{eq:qorder_scaled_descriptors}. Averaged across the ten configurations in 12 dimensions, the normalized mean Fourier interaction order increased at both steps. At $O=6$, it reached about two and a half times its value at $O=2$. Thus, Fourier terms involved more input features on average at higher measurement body orders when weighted by their energy, consistent with the distributions in Fig.~\ref{fig:fourier_energy}.

The effective spectral size of the selected configuration also increased across $O=2,4,6$ at each input dimension. This increase reflected a larger effective number of Fourier coefficients contributing to the total energy. Across the ten configurations in 12 dimensions, the mean normalized logarithmic effective spectral size increased at both steps, nearly doubling from $O=2$ to $O=6$. At each input dimension, this mean also increased at every step of the full sequence $O=2,3,4,5,6$. The input encoding remained fixed across measurement body orders, with the available frequencies for each input coordinate restricted to $\{-1,0,1\}$. The two descriptors therefore characterize changes in feature interactions and the distribution of Fourier energy within this fixed frequency domain. Appendix~\ref{app:structural_results} provides the energy distributions in eight and sixteen dimensions and the unscaled descriptors for the selected configuration and all ten configurations.

\subsection{Performance comparison of quantum and classical models}
\label{subsec:learning_performance}

Based on the preceding Fourier analysis, we compared quantum students with classical models using different input representations across the nine classification tasks (Table~\ref{tab:test_accuracy}). Comparisons across measurement body orders were made at fixed input dimension. For each quantum student and task, circuit depth was selected by validation accuracy. Appendix~\ref{app:supplementary_learning} reports depth comparisons for all tasks and test results for the teacher-circuit model used as a representability control.

At each fixed input dimension, raw-input classical models showed an overall decline in mean test accuracy as the mean Fourier interaction order increased. All evaluated MLP, ResMLP and Transformer configurations had lower mean test accuracy at $O=6$ than at $O=2$. For example, in 12 dimensions, ResMLP-L's mean test accuracy fell from 77.40\% at $O=2$ to 54.13\% at $O=6$, a drop of more than 20 percentage points. At $O=6$, all raw-input classical configurations in 12 dimensions had mean test accuracies close to the 50\% chance level for balanced binary classification.

Introducing periodic features improved classical mean test accuracy on multiple tasks, although the magnitude of improvement varied across tasks. In 12 dimensions, Fourier-MLP-L achieved mean test accuracies of 92.43\% and 73.33\% at $O=2$ and $O=4$, respectively. At both orders, it outperformed the corresponding MLP-L configuration by more than 20 percentage points. At $O=6$, the gain narrowed to just 0.27 percentage points.

Models with explicit interaction features achieved higher mean test accuracy than all raw-input classical configurations on multiple tasks. On the same 12-dimensional $O=6$ task, Fourier-exact-$O$ and Fourier-upto-$O$ achieved similar mean accuracies, and both outperformed Fourier-MLP-L. Fourier-exact-$O$ achieved the highest mean test accuracy among all evaluated classical configurations on this task (69.47\%), exceeding the best raw-input result by 15 percentage points.

\begin{figure*}[t]
    \centering
    \includegraphics[width=\textwidth]{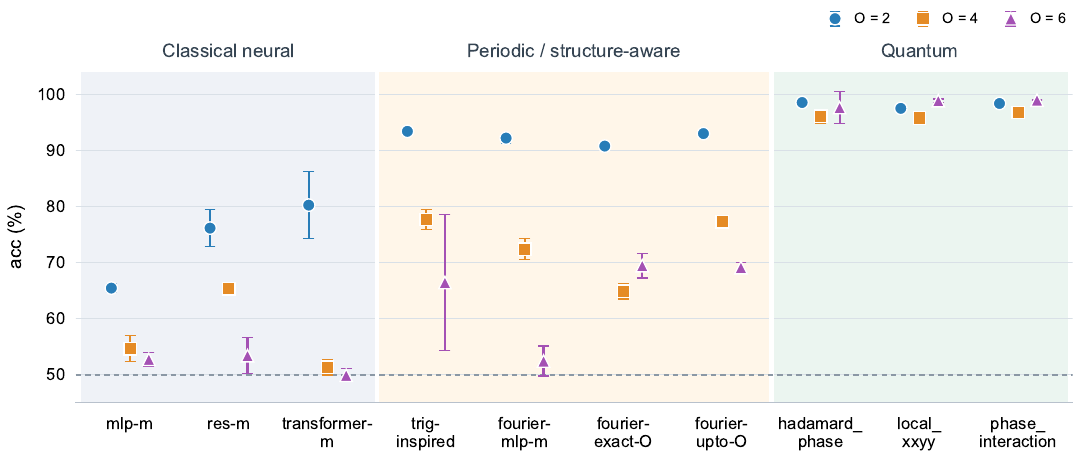}
    \caption{Test accuracy in 12 dimensions. Markers show mean test accuracies across five training seeds, and error bars indicate standard deviations. Colors and marker shapes distinguish measurement body orders $O=2,4,6$. The dashed horizontal line marks the 50\% chance level for balanced binary classification.}
    \label{fig:model_accuracy_12d}
\end{figure*}

Including models with periodic and explicit interaction features raised the highest classical mean on every task relative to the raw-input baselines. This broader comparison narrowed the mean accuracy gap between classical models and quantum students. Nevertheless, all three quantum students achieved higher mean test accuracy than every evaluated classical configuration on each of the nine tasks.

Figure~\ref{fig:model_accuracy_12d} shows the corresponding model comparisons for the 12-dimensional tasks. All three quantum students maintained mean test accuracies above 95\% across the three measurement body orders. The highest classical mean declined at each step, from 93.43\% at $O=2$ to 69.47\% at $O=6$. Trig-inspired led the classical models at $O=2$ and $O=4$, and Fourier-exact-$O$ had the highest classical mean at $O=6$. At this highest order, the three quantum students outperformed Fourier-exact-$O$ by 28.20--29.53 percentage points.

At higher measurement body orders in eight and sixteen dimensions, quantum students also achieved higher mean test accuracy. However, the gaps to the highest classical means varied across tasks. At $n=8, O=6$, the best classical model reached 97.27\% mean test accuracy, trailing the three quantum students by only 0.46--2.30 percentage points. In sixteen dimensions, all three quantum students led the best classical model by more than 10 percentage points at $O=4$. Their lead widened to 28.67--36.00 percentage points at $O=6$.

\subsection{Trainable parameter counts}
\label{subsec:parameterization_depth}

\begin{figure}[tbp]
    \centering
    \includegraphics[width=\linewidth]{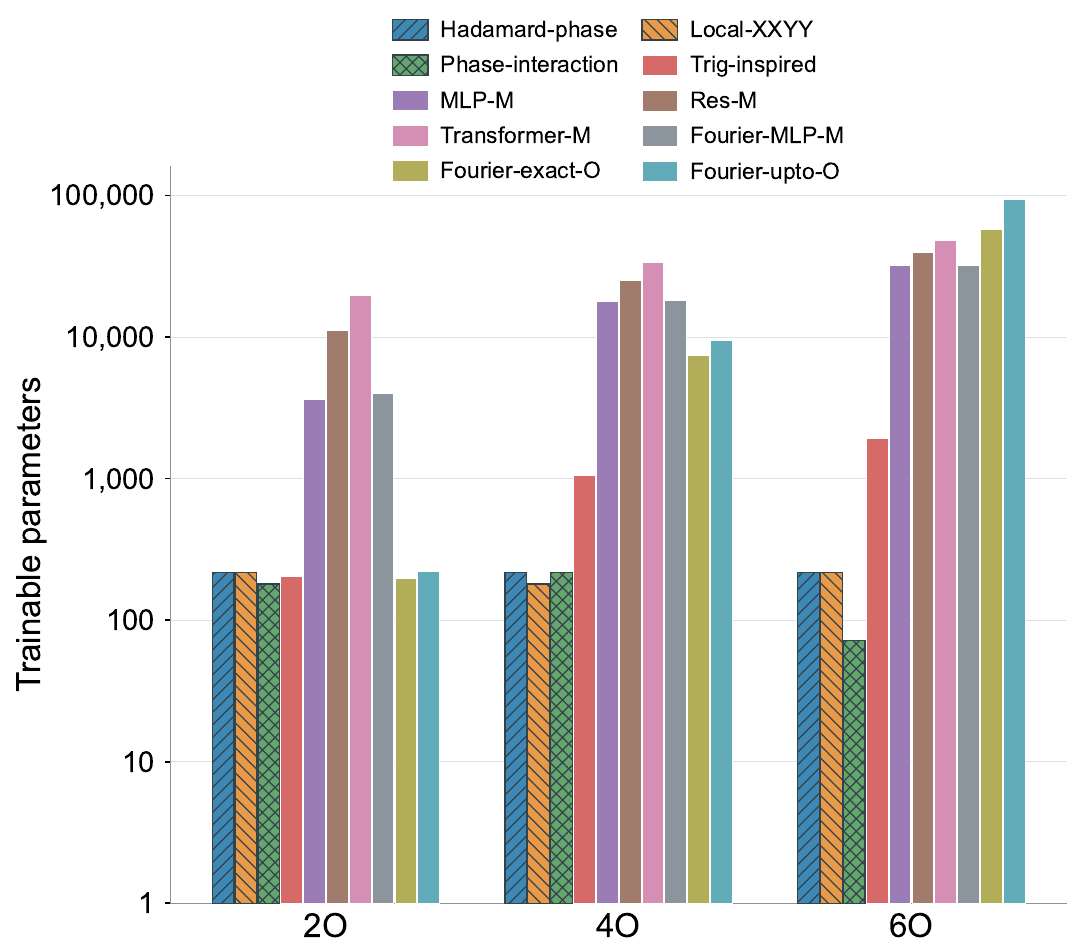}
    \caption{Trainable parameter counts for the 12-dimensional tasks, excluding the parameter count of the common reference classification head. Quantum students use circuit depths selected by validation accuracy, whereas MLP, ResMLP, Transformer and Fourier-MLP use medium-capacity configurations. Positive parameter counts are shown on a logarithmic scale.}
    \label{fig:trainable_parameters}
\end{figure}

We next examined trainable parameter counts for the 12-dimensional tasks (Fig.~\ref{fig:trainable_parameters}). Quantum students used circuit depths selected by validation accuracy, whereas MLP, ResMLP, Transformer and Fourier-MLP used medium-capacity configurations. We counted all trainable model parameters, including those in output projections, normalization layers and classification heads. Within each task, we used the parameter count of the classification head operating on $F$ features as a common reference and subtracted it from every model's total trainable parameter count.

At each measurement body order ($O=2,4,6$), all three quantum students achieved higher mean test accuracy with lower parameter counts than the medium-capacity raw-input models.

\section{Conclusions}
\label{Section6}
We introduced QOrder, a synthetic dataset comprising nine binary classification tasks across input dimensions of $8$, $12$ and $16$ and measurement body orders of $2$, $4$ and $6$. At each input dimension, we fixed the input encoding and teacher circuit while varying the measurement body order $O$. Each readout defined a continuous teacher score function, which we thresholded to obtain binary labels. We used Fourier analysis to characterize these functions and compared classical and quantum classification performance on the resulting tasks.

At each input dimension, mean Fourier interaction order and effective spectral size increased with measurement body order. Accuracy generally declined for raw-input classical models as mean interaction order increased, whereas classical models with structured features and quantum models did not consistently follow this trend. On every task, the best classical mean test accuracy improved when periodic features or explicit feature products were used, narrowing the gap to the quantum models. All three quantum models nevertheless achieved higher mean test accuracy than every evaluated classical configuration on all nine tasks. These means summarize results over five training seeds for each configuration.

These findings apply to the recorded task instances and evaluated model configurations at the fixed sample size and under the prescribed training protocol. QOrder provides a controlled setting for examining which feature interaction structures favor quantum models. It also supports evaluating how far classical models can close the gap by representing these interactions explicitly.

\section{Acknowledgements}
This work was supported by the National Key Research and Development Program of China (Grant No.~2023YFB4502500).

\renewcommand{\bibsection}{\section*{REFERENCES}}

\bibliographystyle{unsrt}
\bibliography{main}

\appendix
\renewcommand{\thesection}{\Alph{section}}
\renewcommand{\thesubsection}{\thesection.\arabic{subsection}}

\section{Implementation details of the QOrder benchmark}
\label{app:qorder_implementation}

\subsection{Teacher parameters}
\label{app:teacher_parameters}

Teacher rotation-angle magnitudes were sampled uniformly from $[\pi/16,\pi/4]$, with signs assigned independently with equal probability. The ten-layer parameter bank was stored in 32-bit floating-point format; the teacher used its first six layers.

Parameters followed the gate order specified in Section~3.1. With zero-based qubit indices, even edges were $(0,1),(2,3),\ldots,(n-2,n-1)$, and odd edges were $(1,2),(3,4),\ldots,(n-1,0)$. Each layer contained $3n$ parameters, so the six-layer teacher parameters were stored as a $6\times 3n$ matrix.

\subsection{Recorded data and consistency checks}
\label{app:measurement_records}
\label{app:data_storage}

Measurement supports were stored as a $12\times O$ integer array, with one Pauli-$Z$ product per row. A length-12 vector stored the normalized weights in the same order.

Samples were shuffled within each class before stratified partitioning. The training, validation and test files contained inputs (\texttt{x}), binary labels (\texttt{y}) and continuous teacher scores (\texttt{score}). Inputs and scores were stored as 32-bit floating-point values, and labels as 64-bit integers.

Metadata recorded the teacher parameters, measurement supports and weights, circuit and parameter-bank identifiers, initialization settings and classification margin.

Before saving, the code checked sample counts, class balance, input uniqueness, split disjointness and label--score consistency. Checks also covered support uniqueness, weight normalization, parameter dimensions and bounds, and unchanged teacher parameters throughout generation.

\section{Fourier derivation and supplementary structural results}
\label{app:fourier_analysis}

\subsection{Pauli-to-Fourier transformation}
\label{app:pauli_fourier}

To compute the Fourier coefficients of the teacher function, we first incorporate the action of the teacher circuit into the measurement observable by defining
\begin{equation}
A_O = U_{\mathrm{T}}^\dagger M_O U_{\mathrm{T}}.
\label{eq:qorder_propagated_observable}
\end{equation}
The teacher score in Eq.~\eqref{eq:qorder_teacher_score} is the expectation value of $A_O$ in the encoded product state $E(\mathbf{x})|0^n\rangle$. To evaluate this expectation, we expand $A_O$ in the Pauli basis:
\begin{equation}
\begin{aligned}
A_O = \sum_{P\in\{I,X,Y,Z\}^{\otimes n}}\alpha_P P,\qquad
\alpha_P = 2^{-n}\operatorname{Tr}(P A_O).
\end{aligned}
\label{eq:app_pauli_expansion}
\end{equation}

Here, $P$ denotes a Pauli string and $\alpha_P$ its expansion coefficient. Each coefficient $\alpha_P$ is real because both $A_O$ and $P$ are Hermitian.

The encoded state is a tensor product of the single-qubit states $R_y(x_i)|0\rangle$. Consequently, the expectation value of each Pauli string factorizes into a product of single-qubit expectation values. For the state $R_y(x_i)|0\rangle$, the expectation values of $I$, $X$, $Y$ and $Z$ are $1$, $\sin x_i$, $0$ and $\cos x_i$, respectively. The sine and cosine factors can be written in exponential form as
\begin{equation}
\begin{aligned}
\sin x_i = \frac{\mathrm{i}}{2}e^{-\mathrm{i}x_i}-\frac{\mathrm{i}}{2}e^{\mathrm{i}x_i},\qquad
\cos x_i = \frac{1}{2}e^{-\mathrm{i}x_i}+\frac{1}{2}e^{\mathrm{i}x_i}.
\end{aligned}
\label{eq:app_trigonometric_expansion}
\end{equation}

The local transformation matrix has frequency rows $(-1,0,+1)$ and Pauli columns $(I,X,Y,Z)$,
\begin{equation}
T=
\begin{pmatrix}
0 & i/2 & 0 & 1/2\\
1 & 0 & 0 & 0\\
0 & -i/2 & 0 & 1/2
\end{pmatrix}.
\label{eq:app_local_transform}
\end{equation}
Applying $T$ along each axis of the Pauli coefficient tensor gives the coefficients in Eq.~\eqref{eq:qorder_fourier_expansion},
\begin{equation}
c_\omega=
\sum_{P\in\{I,X,Y,Z\}^{\otimes n}}
\alpha_P\prod_{i=1}^{n}T_{\omega_i,P_i}.
\label{eq:app_fourier_coefficients}
\end{equation}
The zero $Y$ column removes Pauli strings containing $Y$. For the remaining strings, each non-identity factor maps to a nonzero frequency.

\begin{figure}[b]
    \centering
    \includegraphics[width=\linewidth]{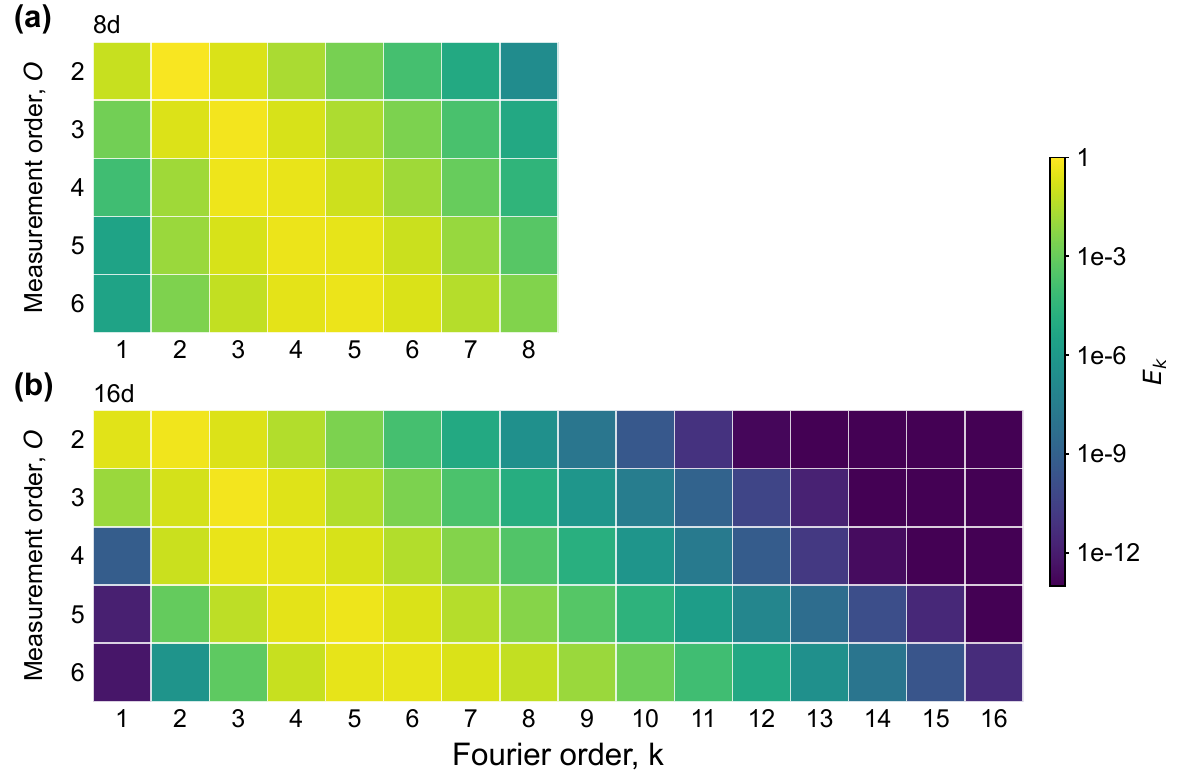}
    \caption{Fourier energy fractions $E_k$ for the selected teacher configuration in \textbf{(a)} eight and \textbf{(b)} sixteen dimensions. The heatmaps show $E_k$ on a common logarithmic color scale for input interaction orders $k=1,\ldots,n$ and measurement body orders $O=2,\ldots,6$. The zero-order contribution is omitted because $E_0=0$.}
    \label{fig:app_fourier_energy}
\end{figure}

\subsection{Energy consistency check}
\label{app:energy_consistency}

Under the uniform measure on $[-\pi,\pi]^n$, the local functions $1$, $\sin x_i$ and $\cos x_i$ are orthogonal, with mean squares $1$, $1/2$ and $1/2$. The second moment of the teacher score is
\begin{equation}
S_P=\mathbb{E}_{x}\!\left[f_O(x)^2\right]=\sum_{P\in\{I,X,Z\}^{\otimes n}}2^{-w(P)}\alpha_P^2,
\label{eq:app_pauli_second_moment}
\end{equation}
where $\mathbb{E}_{x}$ denotes expectation over inputs uniformly distributed on $[-\pi,\pi]^n$, and $w(P)$ counts the non-identity factors in $P$. Parseval's identity gives the corresponding total Fourier energy,
\begin{equation}
S_F=\sum_{\omega\in\{-1,0,1\}^n}|c_\omega|^2=S_P.
\label{eq:app_parseval}
\end{equation}
The implementation evaluates $S_P$ from the Pauli coefficients and $S_F$ from the transformed Fourier coefficients. Their agreement is checked using the relative residual
\begin{equation}
r_{\mathrm{P}}=
\frac{|S_F-S_P|}{\max(|S_P|,\epsilon)},
\label{eq:app_parseval_residual}
\end{equation}
where $\epsilon$ is the machine epsilon used to bound the denominator.

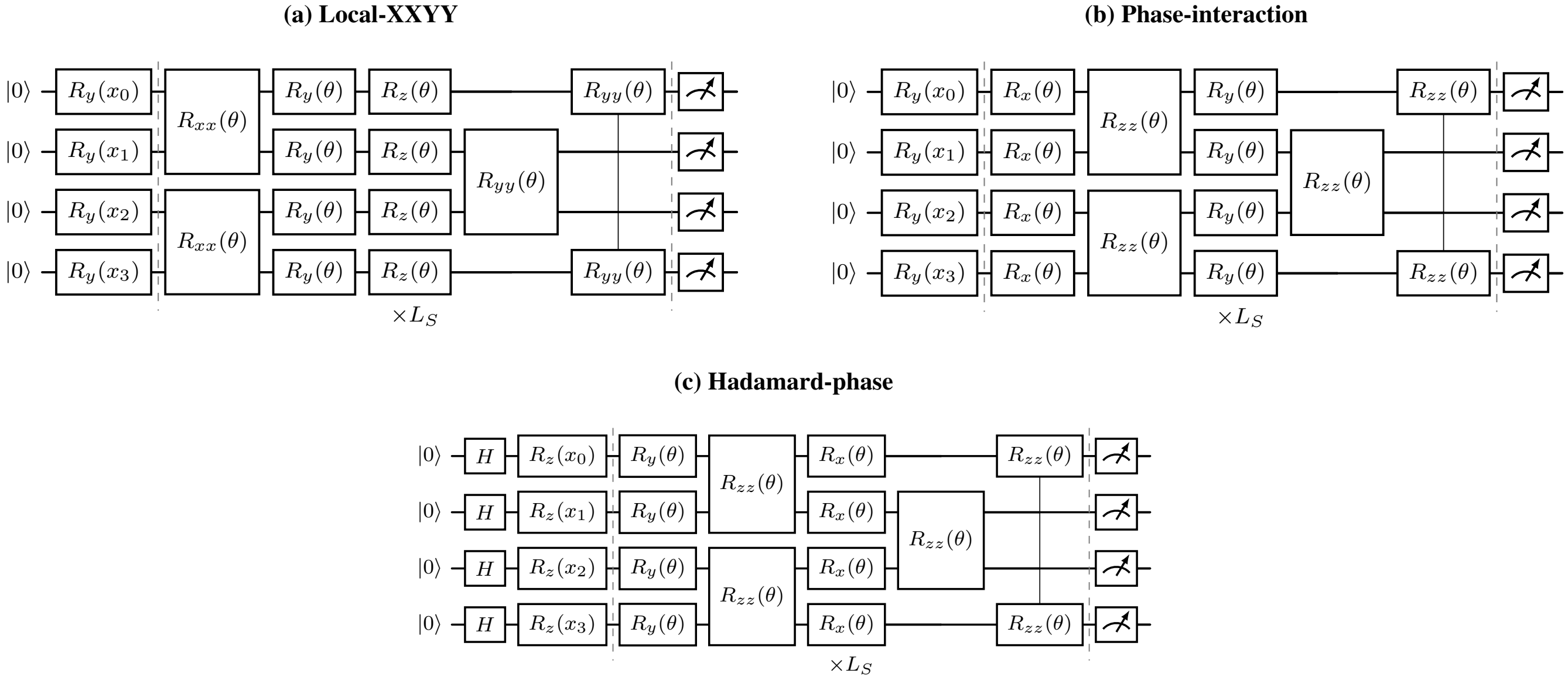
\begin{figure*}[tbp]
\centering
\begingroup
\footnotesize

\begin{minipage}[t]{0.48\textwidth}
\centering
\textbf{(a) Local-XXYY}\par\smallskip
\resizebox{0.98\linewidth}{!}{%
\begin{quantikz}[row sep=0.20cm,column sep=0.18cm]
\lstick{$|0\rangle$} & \gate{R_y(x_0)} \slice[style={draw=gray,dashed,line width=0.45pt}]{} & \gate[2]{R_{xx}(\theta)} \gategroup[4,steps=5,style={draw=none,inner sep=3pt},label style={label position=below,anchor=north,yshift=-1pt}]{$\times L_S$} & \gate{R_y(\theta)} & \gate{R_z(\theta)} & \qw & \gate{R_{yy}(\theta)}\arrow[ddd,dash] \slice[style={draw=gray,dashed,line width=0.45pt}]{} & \meter{} & \qw \\
\lstick{$|0\rangle$} & \gate{R_y(x_1)} & & \gate{R_y(\theta)} & \gate{R_z(\theta)} & \gate[2]{R_{yy}(\theta)} & \qw & \meter{} & \qw \\
\lstick{$|0\rangle$} & \gate{R_y(x_2)} & \gate[2]{R_{xx}(\theta)} & \gate{R_y(\theta)} & \gate{R_z(\theta)} & & \qw & \meter{} & \qw \\
\lstick{$|0\rangle$} & \gate{R_y(x_3)} & & \gate{R_y(\theta)} & \gate{R_z(\theta)} & \qw & \gate{R_{yy}(\theta)} & \meter{} & \qw
\end{quantikz}%
}
\end{minipage}
\hfill
\begin{minipage}[t]{0.48\textwidth}
\centering
\textbf{(b) Phase-interaction}\par\smallskip
\resizebox{0.98\linewidth}{!}{%
\begin{quantikz}[row sep=0.20cm,column sep=0.18cm]
\lstick{$|0\rangle$} & \gate{R_y(x_0)} \slice[style={draw=gray,dashed,line width=0.45pt}]{} & \gate{R_x(\theta)} \gategroup[4,steps=5,style={draw=none,inner sep=3pt},label style={label position=below,anchor=north,yshift=-1pt}]{$\times L_S$} & \gate[2]{R_{zz}(\theta)} & \gate{R_y(\theta)} & \qw & \gate{R_{zz}(\theta)}\arrow[ddd,dash] \slice[style={draw=gray,dashed,line width=0.45pt}]{} & \meter{} & \qw \\
\lstick{$|0\rangle$} & \gate{R_y(x_1)} & \gate{R_x(\theta)} & & \gate{R_y(\theta)} & \gate[2]{R_{zz}(\theta)} & \qw & \meter{} & \qw \\
\lstick{$|0\rangle$} & \gate{R_y(x_2)} & \gate{R_x(\theta)} & \gate[2]{R_{zz}(\theta)} & \gate{R_y(\theta)} & & \qw & \meter{} & \qw \\
\lstick{$|0\rangle$} & \gate{R_y(x_3)} & \gate{R_x(\theta)} & & \gate{R_y(\theta)} & \qw & \gate{R_{zz}(\theta)} & \meter{} & \qw
\end{quantikz}%
}
\end{minipage}

\par\vspace{1.4em}

\begin{minipage}[t]{0.48\textwidth}
\centering
\textbf{(c) Hadamard-phase}\par\smallskip
\resizebox{0.98\linewidth}{!}{%
\begin{quantikz}[row sep=0.20cm,column sep=0.18cm]
\lstick{$|0\rangle$} & \gate{H} & \gate{R_z(x_0)} \slice[style={draw=gray,dashed,line width=0.45pt}]{} & \gate{R_y(\theta)} \gategroup[4,steps=5,style={draw=none,inner sep=3pt},label style={label position=below,anchor=north,yshift=-1pt}]{$\times L_S$} & \gate[2]{R_{zz}(\theta)} & \gate{R_x(\theta)} & \qw & \gate{R_{zz}(\theta)}\arrow[ddd,dash] \slice[style={draw=gray,dashed,line width=0.45pt}]{} & \meter{} & \qw \\
\lstick{$|0\rangle$} & \gate{H} & \gate{R_z(x_1)} & \gate{R_y(\theta)} & & \gate{R_x(\theta)} & \gate[2]{R_{zz}(\theta)} & \qw & \meter{} & \qw \\
\lstick{$|0\rangle$} & \gate{H} & \gate{R_z(x_2)} & \gate{R_y(\theta)} & \gate[2]{R_{zz}(\theta)} & \gate{R_x(\theta)} & & \qw & \meter{} & \qw \\
\lstick{$|0\rangle$} & \gate{H} & \gate{R_z(x_3)} & \gate{R_y(\theta)} & & \gate{R_x(\theta)} & \qw & \gate{R_{zz}(\theta)} & \meter{} & \qw
\end{quantikz}%
}
\end{minipage}

\par
\endgroup
\caption{Four-qubit diagrams of \textbf{(a)} Local-XXYY, \textbf{(b)} Phase-interaction and \textbf{(c)} Hadamard-phase. The region between gray dashed lines is repeated $L_S$ times. The symbol $\theta$ denotes trainable parameters, independent for distinct gates and layers. The connected endpoint boxes on the first and fourth wires represent a single periodic two-qubit gate.}
\label{fig:quantum_student_circuits}
\end{figure*}

\begin{table}[tbp]
    \centering
    \caption{Fourier descriptors of the teacher configurations before the display normalization in Eq.~\eqref{eq:qorder_scaled_descriptors}. Entries for $k_F$ and $N_{\mathrm{eff},F}$ give the mean $\pm$ sample standard deviation across ten teacher parameter configurations. $k_F^\ast$ and $N_{\mathrm{eff},F}^\ast$ give the corresponding values for the selected teacher configuration. Classification tasks use $O=2,4,6$, and the structural analysis also includes $O=3,5$.}
    \label{tab:app_fourier_descriptors}

    \small
    \setlength{\tabcolsep}{2pt}
    \renewcommand{\arraystretch}{1.1}

    \begin{tabular*}{\columnwidth}{@{\extracolsep{\fill}}cccccc@{}}
        \toprule
        $n$ & $O$ & $k_F$ & $k_F^\ast$ & $N_{\mathrm{eff},F}$ & $N_{\mathrm{eff},F}^\ast$ \\
        \midrule
        \multirow[c]{5}{*}{8}
            & 2 & 2.117 $\pm$ 0.104 & 2.158 &   50.42 $\pm$ 16.02  &   66.79 \\
            & 3 & 3.018 $\pm$ 0.172 & 3.015 &   92.94 $\pm$ 42.02  &  108.02 \\
            & 4 & 3.718 $\pm$ 0.182 & 3.623 &  211.22 $\pm$ 75.96  &  169.45 \\
            & 5 & 4.263 $\pm$ 0.250 & 4.346 &  512.24 $\pm$ 212.38 &  539.44 \\
            & 6 & 4.774 $\pm$ 0.261 & 4.856 &  876.11 $\pm$ 224.81 & 1158.24 \\
        \midrule
        \multirow[c]{5}{*}{12}
            & 2 & 2.179 $\pm$ 0.081 & 2.152 &   41.32 $\pm$ 7.99   &   43.81 \\
            & 3 & 2.931 $\pm$ 0.126 & 2.986 &  106.79 $\pm$ 22.38  &  119.14 \\
            & 4 & 3.769 $\pm$ 0.154 & 3.757 &  216.99 $\pm$ 67.82  &  303.88 \\
            & 5 & 4.562 $\pm$ 0.188 & 4.544 &  604.44 $\pm$ 311.98 &  747.58 \\
            & 6 & 5.574 $\pm$ 0.223 & 5.634 & 1644.92 $\pm$ 698.78 & 2143.63 \\
        \midrule
        \multirow[c]{5}{*}{16}
            & 2 & 2.121 $\pm$ 0.053 & 1.998 &   39.99 $\pm$ 8.79   &   25.52 \\
            & 3 & 3.064 $\pm$ 0.098 & 3.148 &  120.59 $\pm$ 35.73  &  140.93 \\
            & 4 & 3.959 $\pm$ 0.156 & 3.682 &  224.07 $\pm$ 82.46  &  120.70 \\
            & 5 & 4.731 $\pm$ 0.167 & 4.892 &  698.67 $\pm$ 312.43 &  530.86 \\
            & 6 & 5.694 $\pm$ 0.272 & 5.882 & 1693.89 $\pm$ 885.29 & 2437.32 \\
        \bottomrule
    \end{tabular*}
\end{table}

\begin{table}[tbp]
    \centering
    \caption{Classical model configurations at small (S), medium (M) and large (L) capacities.
    MLP and Fourier-MLP entries give the width of each hidden layer.
    ResMLP entries give (hidden width, number of residual blocks).
    Transformer entries give (embedding width, number of encoder layers, feed-forward width).}
    \label{tab:app_model_configurations}

    \small
    \setlength{\tabcolsep}{3pt}
    \renewcommand{\arraystretch}{1.1}

    \begin{tabular*}{\columnwidth}{@{\extracolsep{\fill}}lccc@{}}
        \toprule
        Model & S & M & L \\
        \midrule
        MLP / Fourier-MLP
            & 16 & 32 & 64 \\
        ResMLP
            & $(16,2)$ & $(32,2)$ & $(64,3)$ \\
        Transformer
            & $(16,2,32)$ & $(32,2,64)$ & $(32,4,64)$ \\
        \bottomrule
    \end{tabular*}
\end{table}

\begin{table*}[tbp]
    \centering
    \caption{Validation accuracy (\%) of quantum student models at circuit depths of one to six layers. The table covers nine tasks defined by input dimensions $n=8,12,16$ and measurement body orders $O=2,4,6$. Entries report means (sample standard deviations) across five training seeds. For each model and task, boldface marks the result at the depth selected based on mean validation accuracy.}
    \label{tab:app_depth_validation}

    \footnotesize
    \setlength{\tabcolsep}{2.5pt}
    \renewcommand{\arraystretch}{1.12}

    \begin{tabular*}{\textwidth}{
        @{\extracolsep{\fill}}clcccccc@{}
    }
        \toprule
        $(n,O)$ & \multicolumn{1}{c}{Model}
        & 1 layer & 2 layers & 3 layers
        & 4 layers & 5 layers & 6 layers \\
        \midrule

        \multirow[c]{3}{*}{$(8,2)$}
        & Hadamard-phase
        & 91.73(0.19) & 98.50(0.20) & 98.97(0.38)
        & 99.23(0.19) & 99.33(0.12) & \textbf{99.43(0.09)} \\
        & Local-XXYY
        & 90.37(0.18) & 91.77(0.28) & 94.57(0.73)
        & 95.50(0.94) & 96.27(1.01) & \textbf{96.47(0.94)} \\
        & Phase-interaction
        & 91.97(0.18) & 98.23(0.22) & 98.57(0.35)
        & 99.13(0.25) & 99.33(0.17) & \textbf{99.37(0.14)} \\
        \midrule

        \multirow[c]{3}{*}{$(8,4)$}
        & Hadamard-phase
        & 76.07(4.59) & 86.37(6.68) & 88.37(6.49)
        & 95.30(6.71) & 98.70(1.23) & \textbf{99.07(0.60)} \\
        & Local-XXYY
        & 73.13(0.14) & 85.67(0.31) & 94.50(0.77)
        & 97.50(0.57) & 98.40(0.61) & \textbf{98.60(0.32)} \\
        & Phase-interaction
        & 82.17(0.12) & 96.37(0.82) & 98.23(0.28)
        & 98.73(0.19) & 99.13(0.30) & \textbf{99.43(0.25)} \\
        \midrule

        \multirow[c]{3}{*}{$(8,6)$}
        & Hadamard-phase
        & 79.50(5.42) & 86.87(4.98) & 94.97(5.10)
        & 94.47(7.46) & \textbf{98.70(2.45)} & 97.67(3.45) \\
        & Local-XXYY
        & 76.37(0.14) & 87.20(1.60) & 97.67(2.11)
        & 99.27(0.55) & \textbf{99.47(0.07)} & 99.43(0.09) \\
        & Phase-interaction
        & 86.17(0.12) & 98.20(0.25) & 99.50(0.12)
        & 99.90(0.15) & 99.90(0.15) & \textbf{100.00(0.00)} \\
        \midrule

        \multirow[c]{3}{*}{$(12,2)$}
        & Hadamard-phase
        & 92.37(0.43) & 95.87(0.32) & 96.80(0.30)
        & 97.17(0.24) & 97.43(0.30) & \textbf{98.00(0.12)} \\
        & Local-XXYY
        & 94.63(0.14) & 94.17(0.00) & 96.50(0.24)
        & 96.57(0.22) & 96.67(0.20) & \textbf{96.93(0.19)} \\
        & Phase-interaction
        & 93.07(0.19) & 96.87(0.14) & 97.47(0.25)
        & 97.90(0.15) & \textbf{98.07(0.15)} & 98.00(0.00) \\
        \midrule

        \multirow[c]{3}{*}{$(12,4)$}
        & Hadamard-phase
        & 79.30(5.66) & 94.07(5.67) & 93.10(4.49)
        & 97.07(2.00) & 95.33(2.91) & \textbf{97.77(1.18)} \\
        & Local-XXYY
        & 82.13(0.14) & 88.23(1.98) & 95.47(0.36)
        & 95.90(0.15) & \textbf{96.50(0.20)} & 96.47(0.22) \\
        & Phase-interaction
        & 81.23(0.30) & 97.20(0.22) & 97.37(0.14)
        & 97.97(0.32) & 98.17(0.39) & \textbf{98.33(0.20)} \\
        \midrule
        
        \multirow[c]{3}{*}{$(12,6)$}
        & Hadamard-phase
        & 90.57(4.70) & 96.50(2.91) & 92.83(5.45)
        & 97.87(2.24) & 97.77(3.97) & \textbf{98.23(2.02)} \\
        & Local-XXYY
        & 93.17(0.12) & 95.57(0.30) & 99.00(0.24)
        & 99.10(0.09) & 99.30(0.07) & \textbf{99.33(0.00)} \\
        & Phase-interaction
        & 92.83(0.26) & \textbf{99.53(0.07)} & 99.50(0.00)
        & 99.50(0.12) & 99.53(0.07) & 99.47(0.14) \\
        \midrule

        \multirow[c]{3}{*}{$(16,2)$}
        & Hadamard-phase
        & 82.10(0.35) & 94.50(0.42) & 95.17(0.39)
        & 95.90(0.38) & \textbf{96.23(0.61)} & 96.13(0.64) \\
        & Local-XXYY
        & 83.20(0.22) & 87.73(3.43) & 91.93(0.35)
        & 92.73(1.10) & \textbf{93.33(0.39)} & 93.07(0.43) \\
        & Phase-interaction
        & 81.63(0.58) & 93.60(0.30) & 94.60(0.35)
        & 95.13(0.49) & 95.33(0.39) & \textbf{96.07(0.38)} \\
        \midrule

        \multirow[c]{3}{*}{$(16,4)$}
        & Hadamard-phase
        & 54.73(2.69) & 82.40(3.09) & 84.57(4.65)
        & 85.73(1.75) & \textbf{87.27(2.27)} & 86.57(1.81) \\
        & Local-XXYY
        & 58.13(0.78) & 71.67(7.33) & 82.13(0.72)
        & 83.27(1.18) & \textbf{83.47(0.46)} & 83.07(1.03) \\
        & Phase-interaction
        & 58.50(0.70) & 84.57(0.45) & 85.97(0.18)
        & 87.50(1.31) & 88.07(1.15) & \textbf{88.17(1.41)} \\
        \midrule

        \multirow[c]{3}{*}{$(16,6)$}
        & Hadamard-phase
        & 75.07(3.61) & 85.17(3.41) & \textbf{86.77(3.98)}
        & 86.57(3.89) & 84.40(2.83) & 86.40(5.48) \\
        & Local-XXYY
        & 70.97(1.67) & 74.40(0.90) & 78.93(1.06)
        & 83.00(1.82) & 85.20(1.20) & \textbf{86.03(2.88)} \\
        & Phase-interaction
        & 71.87(1.20) & 87.77(2.74) & 90.83(1.67)
        & 91.30(3.02) & 92.57(0.65) & \textbf{92.73(0.70)} \\
        \bottomrule
    \end{tabular*}
\end{table*}

\subsection{Supplementary structural results}
\label{app:structural_results}

For the selected teacher configuration, Fig.~\ref{fig:app_fourier_energy} extends the Fourier energy distributions in Fig.~\ref{fig:fourier_energy} to $n=8$ and $n=16$.

Table~\ref{tab:app_fourier_descriptors} gives the unscaled Fourier descriptors for the selected teacher configuration and their means and sample standard deviations across all ten configurations. For the selected configuration, the mean Fourier interaction order increased at each step from $O=2$ to $O=6$ at all three input dimensions ($n=8,12,16$). The effective spectral size also increased across the three orders used for classification ($O=2,4,6$) at each input dimension. Across all ten configurations, the mean of each descriptor increased at every step from $O=2$ to $O=6$ at each input dimension.

\section{Model configurations and training details}
\label{app:model_training}

Fig.~\ref{fig:quantum_student_circuits} shows the three quantum student architectures.
The experiments used $n=8,12,16$ qubits with the gate arrangements and periodic connectivity illustrated for four qubits.
Each student encodes the input once before its trainable layers.
Readout returns the expectations of all order-$O$ Pauli-$Z$ products, giving $F=\binom{n}{O}$ features.

MLP and Fourier-MLP use two hidden layers with ReLU activations. ResMLP uses layer normalization and GELU activation in residual blocks whose intermediate width is twice the hidden width. Transformer embeds scalar coordinates as tokens, adds learned coordinate embeddings and applies LayerNorm followed by mean pooling to the encoder output. All Transformer configurations use two attention heads and dropout of 0.05. These four families project their outputs to $F$ features before classification. Table~\ref{tab:app_model_configurations} specifies their small (S), medium (M) and large (L) configurations.

The trig-inspired model sums sine and cosine functions for each coordinate, with trainable amplitudes, frequencies and phases. Products over all coordinate subsets of size $O$ pass through LayerNorm before linear binary classification. The explicit Fourier models use the fixed feature maps defined in Section~3.3, followed by linear binary classifiers.

Under the protocol in Section~\ref{Section4}, each run used 150 epochs and a batch size of 32. Classical model parameters, quantum circuit parameters and classification heads all used an initial learning rate of $10^{-3}$. Cosine annealing used $T_{\max}=150$ epochs and a minimum learning rate of $10^{-5}$. Each configuration was trained with seeds 7, 19, 43, 71 and 101. Sample standard deviations are calculated with a divisor of $5-1=4$. Mean accuracies are reported as percentages, with standard deviations expressed in percentage points.

\section{Supplementary learning results}
\label{app:supplementary_learning}

Table~\ref{tab:app_depth_validation} reports mean validation accuracy for the three quantum students at circuit depths of one to six layers across all nine tasks ($n=8,12,16$ and $O=2,4,6$). Mean validation accuracy was higher at six layers than at one layer for all 27 combinations of model and task. For $(n,O)=(16,6)$, Hadamard-phase achieved its highest mean validation accuracy at three layers, while Local-XXYY and Phase-interaction achieved theirs at six layers.

Table~\ref{tab:app_teacher_control} reports test accuracy for the teacher-circuit model at a fixed depth of six layers. Its hypothesis class contains the teacher decision boundary, as specified in Section~\ref{Section4}. Mean test accuracy remained below 100\% on all nine tasks under the prescribed training protocol.

\begin{table}[H]
    \centering
    \caption{Teacher-circuit model test accuracy with six trainable layers (\%).
    Entries give means (standard deviations) over five training seeds.}
    \label{tab:app_teacher_control}

    \setlength{\tabcolsep}{4pt}
    \renewcommand{\arraystretch}{1.1}

    \begin{tabular*}{\columnwidth}{
        @{\extracolsep{\fill}}cccc@{}
    }
        \toprule
        $n$ & $2O$ & $4O$ & $6O$ \\
        \midrule
        8
        & 98.47(0.25) & 98.47(0.27) & 98.53(0.07) \\
        12
        & 98.00(0.26) & 96.80(0.32) & 99.47(0.18) \\
        16
        & 95.47(0.51) & 87.00(2.15) & 89.97(1.54) \\
        \bottomrule
    \end{tabular*}
\end{table}

\end{document}